# Low-Density InAs/InP Quantum Dots for Short-Wave Infrared (SWIR) Single-Photon Sources: Density and Wavelength Control by MOVPE Growth Parameters

*Jan Mikołaj Śmigiel, Paweł Mrowiński,* Michał Rygała, Paweł Holewa, Mikołaj Badura, Adam Szyszka, Damian Radziewicz, Beata Ściana, Marcin Syperek*

J. M. Śmigiel, P. Mrowiński, M. Rygała, P. Holewa, M. Syperek: Department of Experimental Physics, Faculty of Fundamental Problems of Technology, Wrocław University of Science and Technology, Wyb. Wyspiańskiego 27, 50-370 Wrocław, Poland

M. Badura, A. Szyszka, D. Radziewicz, B. Ściana: Faculty of Electronics, Photonics and Microsystems, Wrocław University of Science and Technology, Janiszewskiego 11/17, 50-372 Wrocław, Poland

* E-mail: pawel.mrowinski@pwr.edu.pl

Funding: We acknowledge financial support from the National Science Centre (Poland) under Projects No. 2023/50/E/ST7/00581 and 2025/57/B/ST7/04916 (TSUNAMI). P. H. was supported by the Polish National Agency for Academic Exchange under the Polish Returns program.

**Abstract:** Controlled quantum dot density and emission wavelength are key to integrating epitaxial single-photon emitters into telecom nanophotonic devices. InAs/InP quantum dots (QDs) are grown by metalorganic vapor-phase epitaxy (MOVPE) in the Stranski–Krastanov growth mode using two nominal InAs coverages (1.1 and 1.4 monolayers, ML) and varying $PH_3/AsH_3$ flow ratios. Atomic force microscopy and photoluminescence (PL) measurements show two distinct growth regimes. Close to the 2D–3D growth transition (1.1 ML), increasing the $PH_3$ co-flow leads to a reduction in QD density by more than two orders of magnitude (from $3.9 \times 10^8$ to $2.4 \times 10^6$ $cm^{-2}$) with a corresponding ensemble emission blueshift of ~70 meV. At the higher InAs coverage (1.4 ML), the emission is blueshifted by ~29 meV and the density is essentially constant at $2.2 \times 10^9$ $cm^{-2}$ until further $PH_3$ co-flow leads to a reduction in density. Wide-field PL imaging shows spatially isolated, optically active telecom-wavelength emitters with densities as low as $1.0×10^4$ $cm^{-2}$ in the 1550/40 nm window. High-spatial-resolution PL shows clearly resolved emission lines from individual bright spots. These MOVPE growth regimes allow the controlled selection of both QD density and emission wavelength for deterministic integration into nanophotonic devices operating in the telecom C-band.

## 1. Introduction

Epitaxial quantum dot (QD) nanostructures have attracted considerable attention in recent years because of their physical properties originating from the three-dimensional confinement of charge carriers. In the case of III-V material systems, the emission wavelength range spans the short-wave infrared (SWIR), often defined as about 0.9–2.5 µm, and reports from the late 1990s and early 2000s demonstrated large ensembles of InAsSb/InP quantum dots emitting at 1.7–2.2 µm at room temperature [1], an InAs/InP quantum dash laser operating at room temperature at 1.66 µm [2] or, for InAs/GaAs, laser emission at 1.3 µm [3]. In parallel, the concept of using a single epitaxial quantum dot as an on-demand photon source in cryogenic conditions emerged for InGaAs/GaAs [4] at 900 nm as an important device for quantum communication and computing with flying qubits replacing electronic circuits. By exploring optical properties on the single QD level together with high-quality photonic structures that can serve as optical resonators, nanophotonics has developed considerably, providing mostly proof-of-concept experimental results such as high-purity single-photon sources [5], sources of polarization-entangled photon pairs [6], sources of indistinguishable photons in a consecutive manner [7,8] or a strongly coupled exciton in a cavity [9]. This potential of single QDs created the need to make the quantum emitter more practical in use. First, there is a need to enhance the source brightness by improving the collection efficiency [10] and enhancing the recombination rate of the excited states [11]. Next, because cryogenic conditions are needed, approaches were proposed to couple single QD emission into an optical fiber and to keep the sample at cryogenic conditions in more compact cryocoolers [12–15]. Another approach relies on the fact that single QD emission can be coupled to a waveguide and on-chip photonic integrated circuits can serve as a computation platform without the need of photon outcoupling, so the system can stay cooled down in closed-cycle cryostats, which also became more practical in use recently [12]. Many studies have therefore addressed high coupling efficiencies to waveguides, including heterogeneous integration [16,17] by pick-and-place methods [18], as well as on providing main building blocks such as a symmetric on-chip splitter, e.g. a 2×2 directional coupler [19] or a multimode-interference region [20], and specialized photonic crystal waveguides for directional emission [21].

All the mentioned ideas require high-quality, spatially isolated single QDs. To achieve this, one needs a fabrication process that controls the emission wavelength range as well as the areal QD density. Providing a QD density below $10^9$ $cm^{-2}$ allows one to find an emitter which can be excited with a specific excitation scheme and whose emission is free of background signal coming from other QDs or wetting layer (WL) states. On the other hand, the coupling of the system to photonic structures is more challenging, so there is a need to control the position directly, by site-controlled growth enabling a marker-free approach [22], or by a deterministic approach for integration, which requires experimental preselection of the QD and verification of its position, e.g. by far-field optical lithography [23], cathodoluminescence as an element of in-situ electron-beam lithography [10], or marker-based photoluminescence imaging [24–26]. The two approaches put different demands on the QD density. Deterministic integration needs emitters in the target band that are separated by much more than the imaging resolution and few other QDs within the device, i.e. densities of $10^6$–$10^7$ $cm^{-2}$, whereas non-deterministic fabrication of device arrays needs enough emitters in the target band within every device, i.e. densities of the order of $10^9$ $cm^{-2}$ with the ensemble emission with no multimodal distribution, which implies high homogeneity of the system. In Stranski–Krastanov growth of InAs/InP both quantities are coupled: low densities are obtained close to the 2D–3D transition, where large islands are formed, and higher InAs coverage gives denser ensembles of smaller dots [27]. Phosphine added during the QD growth incorporates phosphorus into the dots and shifts their emission to shorter wavelengths, while the density of a dense ensemble remains unchanged [28], and near-critical growth allows the density to be tuned over three orders of magnitude [29].

In this work, we investigate the control of areal density and emission wavelength of InAs/InP QDs grown by metalorganic vapor-phase epitaxy (MOVPE) in the Stranski–Krastanov growth mode. We systematically vary the nominal InAs coverage and the $PH_3/AsH_3$ flow ratio to identify growth conditions that give rise to both sparse and dense QD ensembles. Atomic force microscopy (AFM) gives quantitative data on QD density and morphology, and photoluminescence (PL) provides the corresponding optical data. We find distinct regimes in which the QD density can be dramatically reduced and the emission wavelength can be tuned with very little change in density. We use wide-field PL imaging and high-spatial-resolution

PL (microPL) to confirm the presence of spatially isolated telecom-wavelength emitters, which are ideal for subsequent deterministic integration into nanophotonic devices.

## 2. Experimental details

The Stranski–Krastanov QDs presented in this work were grown in an AIXTRON CCS 3×2” MOVPE reactor, using trimethylindium (TMIn), phosphine ($PH_3$) and arsine ($AsH_3$) as growth precursors, with $H_2$ as the carrier gas. First, a 200 nm InP buffer layer was grown on S-doped InP (001) substrates at 645 °C. The temperature was lowered to 510 °C under $PH_3$ (1 min 30 s) and stabilized for 3 min before QD growth. During the subsequent switch from $PH_3$ to $AsH_3$, the surface was annealed under $AsH_3$ alone for 4 s. Next, the TMIn and $AsH_3$ molar flows were set to 4.8 and 446.4 µmol/min, respectively, corresponding to an $AsH_3$/TMIn flow ratio of 93. $PH_3$ was added at a $PH_3/AsH_3$ ratio ($R$) between $R = 0$ and $R = 40$ (also denoted as $AsH_3:PH_3 = 1:R$), and InAs with nominal thicknesses of 1.1 monolayers (ML) (sample series A) and 1.4 ML (sample series B) were deposited. There was no growth interruption before capping. The nanostructures were then overgrown with a 200 nm-thick InP capping layer, starting with the first 10 nm grown at 510 °C, the next 100 nm during the temperature ramp to 645 °C, and the last 90 nm at 645 °C. On top of the capping layer, a second QD layer was deposited under identical growth conditions to the buried one and left uncapped for AFM analysis.

The nominal InAs thickness is estimated from the InP growth rate measured in the same reactor at 510 °C, 1.169 µm/h at a TMIn flow of 34.05 µmol/min, scaled linearly to the TMIn flow used for the QDs. We assume that one InAs monolayer grown pseudomorphically on InP(001) contains as many In atoms per unit area as one InP monolayer (0.293 nm), so this corresponds to 0.16 ML/s, and 7 s and 9 s of deposition correspond to 1.1 and 1.4 ML (estimated uncertainty of about ±10%). This thickness does not include the InAs formed by As/P exchange during the $AsH_3$ anneal and the deposition. No 3D islands form after 6 s (0.9 ML), so under our conditions the 2D–3D transition lies between 0.9 and 1.1 ML. Hasan et al. observed this transition for MOVPE InAs/InP(001) after depositing 1.3 ML of InAs on top of 1.8 ML formed by As/P exchange, with a low density of large islands ($7×10^8$ $cm^{-2}$, about 19 nm high), and denser ensembles of smaller dots only after further deposition [27]. Growth near the transition therefore gives sparse but large dots emitting at long wavelengths, and we add $PH_3$ during growth to shift their emission toward the telecom bands [28]. Table 1 lists all fabricated samples, which differ in InAs thickness and the $AsH_3:PH_3$ ratio, together with summarized respective

AFM and PL results. On this scale, the series labeled with “A” (A1–A6, 1.1 ML) lies just above the transition, and series B (B1–B6, 1.4 ML) lies about 0.3 ML further above it. $PH_3$ is added to the constant TMIn and $AsH_3$ flows during InAs deposition, at $AsH_3$:$PH_3$ ratios from 1:0 to 1:14 in series A and from 1:0 to 1:40 in series B. Such a large $PH_3$ excess is needed because at the QD growth temperature of 510 °C phosphine decomposes much less efficiently than arsine, so the phosphorus fraction in the dots stays far below the $PH_3$ fraction in the gas phase [28].

**Table 1.** Samples and results. $n_{AFM}$: AFM density; h: median height of the main family ($h < 20$ nm); nPL: PL density in the 1550/40 nm band; FWHM: full width at half maximum of the ensemble PL; HP: high excitation power (>1 mW); LP: low excitation power (<1 mW); –: not measured.

| Sample | InAs (ML) | $AsH_3$:$PH_3$ | $n_{AFM}$ ($10^8$ $cm^{-2}$) | h (nm) | PL peak, nm (eV) | FWHM (meV) | $n_{PL}$ ($cm^{-2}$) |
| --- | --- | --- | --- | --- | --- | --- | --- |
| A1 | 1.1 | 1:0 | 3.89 ± 0.20 | 17.1 ± 0.3 | 1894 (0.655) | 25.0 (LP)<br>70.8 (HP) | – |
| A2 | 1.1 | 1:1 | 3.76 ± 0.39 | 17.6 ± 0.3 | 1826 (0.679) | 74.7 (HP) | $4.7×10^5$ |
| A3 | 1.1 | 1:4 | 2.04 ± 0.29 | 14.4 ± 0.4 | 1800 (0.689) | 48.4 (HP) | – |
| A4 | 1.1 | 1:8 | 0.343 ± 0.066 | 14.6 ± 0.2 | 1709 (0.725) | 60.7 (HP) | $7.0×10^4$ |
| A5 | 1.1 | 1:12 | 0.225 ± 0.034 | 14.0 ± 0.4 | 1701 (0.729) | 89.1 (HP) | $1.0×10^4$ |
| A6 | 1.1 | 1:14 | 0.024 ± 0.008 | 13.8 ± 0.1 | 1708 (0.726) | 90.1 (HP) | $2.7×10^4$ |
| B1 | 1.4 | 1:0 | 21.9 ± 1.0 | 14.0 ± 0.1 | 1860 (0.667) | 35.2 (HP) | – |
| B2 | 1.4 | 1:1 | 22.1 ± 1.5 | 14.5 ± 0.1 | 1845 (0.672) | 35.5 (HP) | $1.8×10^6$ |
| B3 | 1.4 | 1:4 | 23.2 ± 1.1 | 14.1 ± 0.1 | 1814 (0.683) | 32.7 (HP) | – |
| B4 | 1.4 | 1:8 | 20.7 ± 1.0 | 13.7 ± 0.1 | 1782 (0.696) | 33.2 (HP) | $2.5×10^6$ |
| B5 | 1.4 | 1:24 | 13.4 ± 0.7 | 13.7 ± 0.1 | 1712 (0.724) | 51.4 (HP) | $5.5×10^6$ |
| B6 | 1.4 | 1:40 | 6.6 ± 0.5 | 14.5 ± 0.2 | 1646 (0.753) | 89.0 (HP) | – |

Surface topography of the uncapped QD layer was observed by atomic force microscopy (AFM) using a Bruker Nanoscope MultiMode V system. The measurements were performed in tapping mode under ambient air conditions (25 °C and 35% relative humidity) at a maximum scanning speed of 6 µm/s. SuperSharpSilicon™ tips from NANOSENSORS with a typical tip radius of 2 nm and a nominal resonance frequency of 330 kHz were employed for characterization. The images were leveled with a second-order polynomial and a row median fitted to background pixels only, and QDs were counted as regions higher than 2 nm. For the sparse samples A4, A5, and A6, a 150 nm frame was removed from each image before leveling to exclude edge artifacts, and a region was counted as a dot only if its maximum exceeded 8 nm, because line noise reaches about 7 nm in these scans. For the other samples, these two criteria change the density by less than half of its uncertainty. The densities of A4, A5, and A6 are based on 38 dots in five fields (111 $µm^2$), 46 dots in six fields (205 $µm^2$), and 18 dots in eight fields (753 $µm^2$), respectively. The uncertainty of $n_{AFM}$ combines in quadrature the counting error or, where larger, the scatter between fields (between the quadrants of the scan for samples measured in a single field) and the change of the count with the height threshold. Heights are medians of the main family ($h < 20$ nm) from scans with a pixel size of 10 nm or less; islands higher than 20 nm were counted separately. The uncertainty of $h$ is half of the 68% bootstrap interval of the median, or $1.253\ s/\sqrt{n}$ ($s$: standard deviation, $n$: number of dots) for A4–A6. To visualize the atomic steps of the surface, the height maps in Figure 1 were combined with weak relief shading calculated from heights clipped at ±1 nm and smoothed with a Gaussian filter ($\sigma = 20$ nm). Photoluminescence (PL) spectroscopy, high-spatial-resolution PL (microPL) and PL imaging experiments were performed in a customized He-flow cryostat (Janis ST-500) at a temperature of about 10 K. The cryostat has a microscope objective inside and the sample is mounted on an x-y-z piezo stack. The excitation was provided by a 787 nm line from a continuous-wave laser (Coherent Cube) or an 805 nm pulsed laser with an 80 MHz repetition rate (PicoQuant PDL). For the PL spectra, we used a ×10 magnification microscope objective. For microPL imaging and high-resolution spectra, a ×20 magnification, numerical aperture 0.4, infinity-corrected objective was used (Mitutoyo M plane APO NIR). The PL was dispersed by a 550 mm focal-length spectrometer (Acton SpectraPro SP-500i) equipped with a liquid-nitrogen-cooled InGaAs linear detector operating in the spectral range of 1.0–2.2 µm (Teledyne PyLON-IR). Another output port was used for a fiber-coupled superconducting nanowire single-photon detector (SNSPD) system, which allows triggered time-resolved analysis. PL imaging was performed with a thermoelectrically cooled 2D InGaAs camera operating up to 1700 nm (EHD). To provide uniform wide-field excitation, we used an expanded laser beam focused on the back focal plane of the objective. Unless stated otherwise, the images were taken through a 1550/40 nm band-pass filter, and the density of optically active QDs within the given spectral band was estimated by software-assisted counting of bright spots per 400×320 $µm^2$ field of view.

# 3. Results

## *3.1. Morphology of surface quantum dots*

Figure 1 shows selected AFM images of both QD series for 5×5 $\mu m^2$ scans. Without phosphine, 1.1 ML of InAs gives a dot density of $(3.89 \pm 0.20) \times 10^8$ $cm^{-2}$ (sample A1) and 1.4 ML gives $(2.19 \pm 0.10) \times 10^9$ $cm^{-2}$ (sample B1). The two coverages respond to phosphine differently (Figure 2a). In series B, the density stays within 6% of its initial value up to $R = 8$ and halves only near $R \approx 28$. In series A, it halves already at $R \approx 4$ and falls by more than two orders of magnitude at $R = 14$. The $PH_3/AsH_3$ ratio needed to lower the density thus grows with coverage.

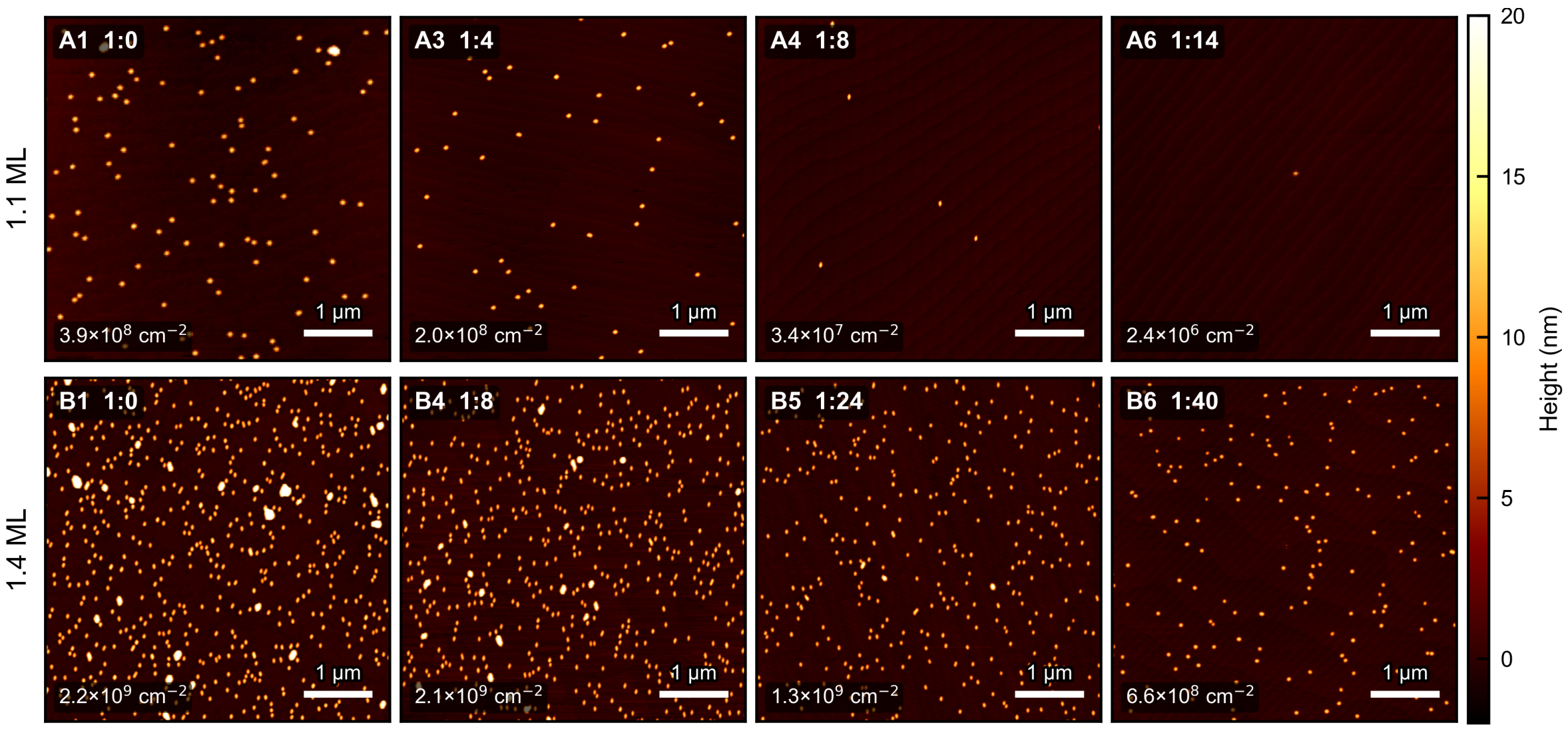

**Figure 1.** AFM images (5×5 $\mu m^2$) of surface dots of series A (1.1 ML) and B (1.4 ML); the $PH_3$ co-flow ($AsH_3$:$PH_3$) increases from left to right. Each panel gives the dot density. Color encodes height on a linear scale.

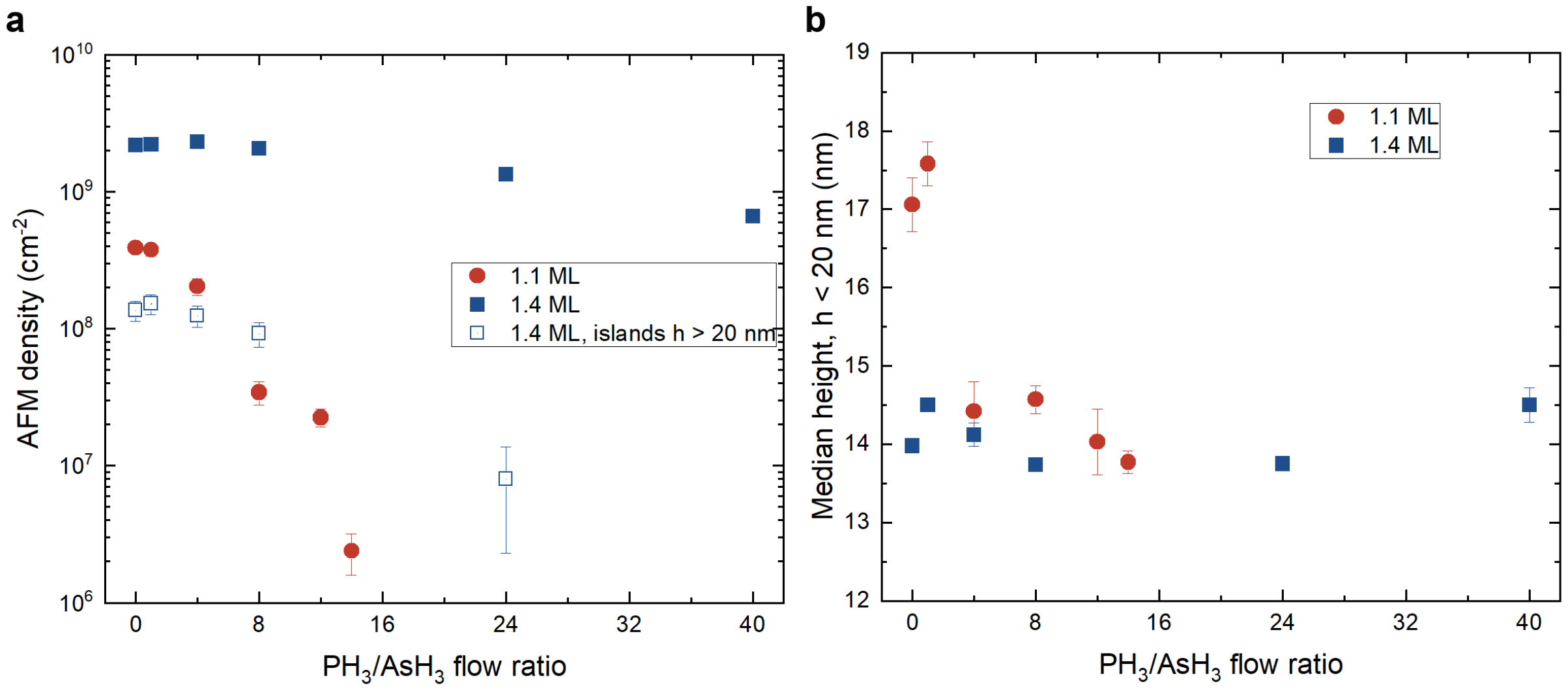

**Figure 2.** a) AFM density versus $PH_3/AsH_3$ ratio; open squares: islands higher than 20 nm in series B (none found at $R = 40$). b) Median height of the main family ($h < 20$ nm). Error bars: uncertainties defined in Section 2.

In series B, the main family has median heights of 13.7–14.5 nm for all ratios, without a trend in $R$ (Figure 2b). In series A, the height drops from 17.1–17.6 nm (A1, A2) to 14.0–14.6 nm (A3–A5) and 13.8 nm in A6, within the height range of series B. Series B also contains islands higher than 20 nm (up to about 45 nm) at $(0.9–1.5) \times 10^8$ $cm^{-2}$ for $R \leq 8$. Their density drops to $8 \times 10^6$ $cm^{-2}$ at $R = 24$, and none were found at $R = 40$.

### *3.2. Photoluminescence studies of buried quantum dots*

Figure 3a presents the excitation-power-dependent PL spectra of sample A1. At low excitation powers, the emission is dominated by a pronounced band centered near 1894 nm. With increasing excitation power, a second emission band emerges on the high-energy side of the spectrum and progressively becomes the dominant spectral feature. This higher-energy band is tentatively attributed to radiative recombination from excited QD states, particularly the p-shell states. The energy separation between the two emission bands is approximately 41 meV. Time-resolved PL measurements support this assignment. While the PL decay time of approximately 1.5 ns measured near 1894 nm is consistent with typical radiative lifetimes reported for InAs/InP QDs [30], it decreases monotonically toward shorter emission wavelengths, reaching approximately 0.5 ns. This reduction is consistent with expected excited-state dynamics, where rapid intradot carrier relaxation to lower-energy states provides an additional decay channel. These observations support the interpretation that the emission likely originates from a relatively uniform population of QDs with inhomogeneous broadening of approximately 25 meV, arising from small variations in dot morphology and composition. This behavior contrasts with that of QD ensembles characterized by multimodal height distributions, which typically exhibit several spectrally adjacent, independently broadened emission bands [31]. Nevertheless, even a highly uniform QD ensemble with a relatively low areal density of approximately $1 \times 10^9$ $cm^{-2}$ may contain a small fraction of atypical nanostructures. Such QDs could contribute additional ground-state emission within the telecom C- and L-bands (1530–1625 nm) or produce spectral features overlapping with the excited-state emission of the dominant QD population. Under strong optical excitation, saturation of the dominant QD population may favor carrier capture by smaller QDs or nanostructures with different compositions, giving rise to additional higher-energy ground-state emission. This mechanism could account for the weak high-energy emission tail observed in Figure 3a at excitation powers exceeding 1 mW. Excitation powers on the order of milliwatts are often required for ensemble PL characterization of InAs/InP QDs under above-bandgap excitation. This relatively high excitation power is associated with the substantial carrier population of the InAsP wetting layer, which gives rise to strong competing luminescence. A sufficiently high density of photogenerated carriers must therefore be established to achieve efficient population of the QD states. The corresponding wetting-layer emission occurs in the 1050–1150 nm spectral range, as shown in the inset of Figure 3a.

Phosphorus incorporation into the QDs is expected to shift the emission of both series to shorter wavelengths because the QD energy band gap increases. In Figure 3b, we show the PL results at a high excitation power of 2 mW. First, by comparing the two samples with no added phosphorus (1:0) and different nominal InAs thicknesses, which yield different QD densities, we observe a broader PL peak in the 1.1 ML sample than in the 1.4 ML sample. This trend is also visible along the whole sample series investigated as a function of increasing $R$. The next two samples with a 1:1 ratio show a similar overall spectral distribution, while the spectral blueshift of 24 meV (5 meV) can be extracted for 1.1 (1.4) ML. Further increasing the ratio to 1:4 yields a 34 meV (17 meV) blueshift with respect to the 1:0 case, while the dot density decreases by a factor of 2 for series A and changes negligibly for series B. The surface dot-density variation is also reflected, to some extent, in reduced PL intensity for sample A3, and this tendency is preserved for further changes of the ratio up to 1:14 (sample A6). In sample series B, a noticeable intensity drop starts at $AsH_3$:$PH_3$ = 1:24, and at 1:40 we recorded about 8 times less integrated PL than for samples B1–B4. The PL intensity collapse under similar excitation power conditions is mainly attributed to the smaller number of QDs within the collection spot (~2–4 µm diameter) and the relative increase of the WL states, which provide an efficient recombination channel for hot charge carriers. The smaller QD population also reduces the excited-state component of the spectra, but this is a minor effect. The maximum $R$ of 14 (40) for the 1.1 (1.4) ML samples gives a spectral shift of 71 (87) meV compared with growth without phosphine, which combines a reduced surface density of the dots with emission closer to the telecom bands (C-, L-, U-) used for fiber-optic links and for free-space long-range communication.

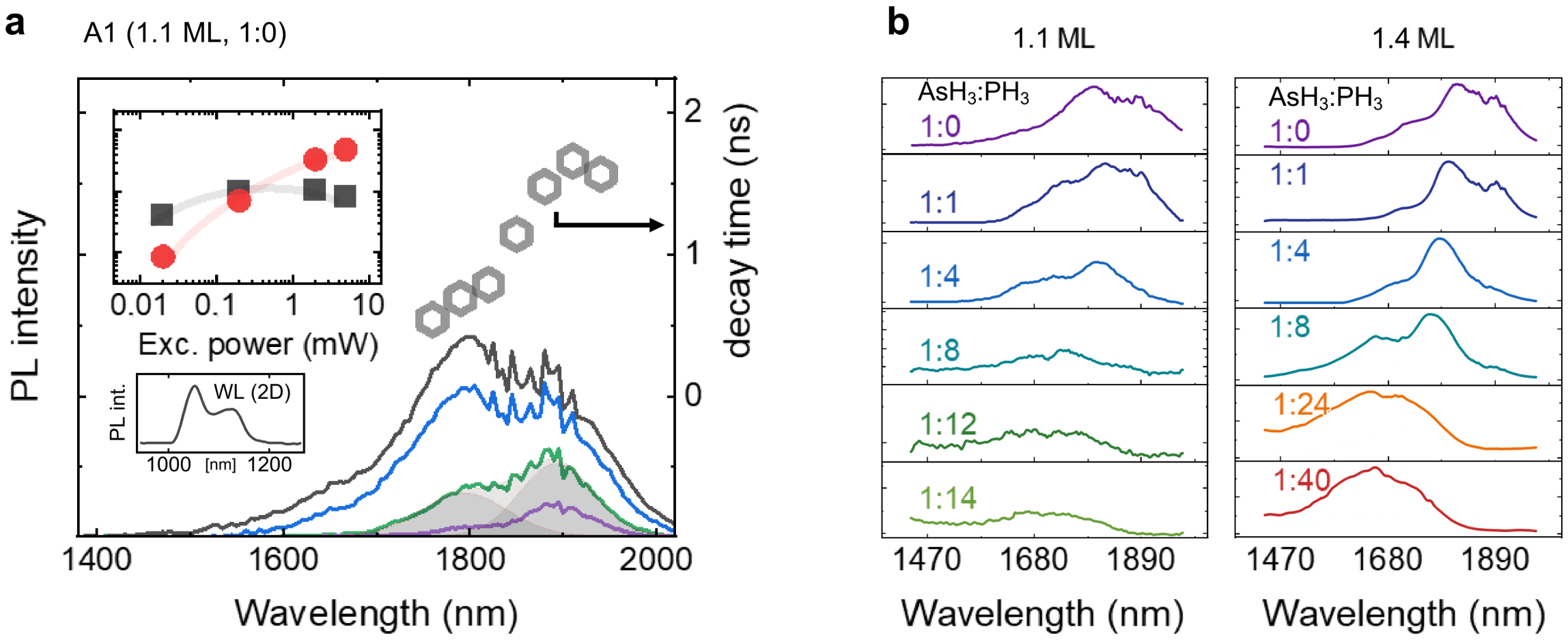

**Figure 3.** a) Excitation power-dependent PL spectra of sample A1 (0.02–7 mW), showing two emission bands attributed to ground- and excited-state recombination in QDs. Hexagons indicate PL decay times (right axis). The upper inset shows the integrated PL intensities of the ground state (squares) and excited-state (circles) emission as a function of excitation power. The lower inset shows the wetting layer (WL) emission at 2 mW excitation. b) PL spectra of QD sample series A1–A6 (1.1 ML) and B1–B6 (1.4 ML) for different $AsH_3$:$PH_3$ flow ratios, recorded at an excitation power of 2 mW.

Figure 4 summarizes the evolution of the PL emission energy and QD surface density as a function of the $PH_3/AsH_3$ flow ratio for sample series A and B. The emission energy shifts are reported relative to the corresponding reference samples grown without $PH_3$, while the QD densities are normalized to their respective reference values. For sample series A (Figure 4a), increasing the $PH_3/AsH_3$ flow ratio produces a significant blueshift of the QD ensemble emission, accompanied by a substantial reduction in QD surface density. The blueshift increases rapidly, reaching approximately 70 meV at a flow ratio of 8, and subsequently remains nearly constant despite a further decrease in QD density. The WL emission exhibits a similar trend, although with a considerably smaller blueshift, reaching approximately 30 meV at the highest flow ratios. In contrast, sample series B shows a markedly different dependence (Figure 4b). Increasing the $PH_3/AsH_3$ flow ratio from 0 to 8 progressively blueshifts the QD emission by about 29 meV, while the QD surface density remains nearly unchanged, with variations within 6%. Furthermore, AFM measurements reveal that the height of the dominant QD population remains constant within ±0.4 nm. Further increasing the flow ratio to 24 and 40 produces additional blueshifts of approximately 28 and 29 meV, respectively, accompanied by successive reductions in QD surface density, approaching a factor of two at each step. Consequently, the total blueshift reaches approximately 87 meV at the highest $PH_3/AsH_3$ flow ratio investigated.

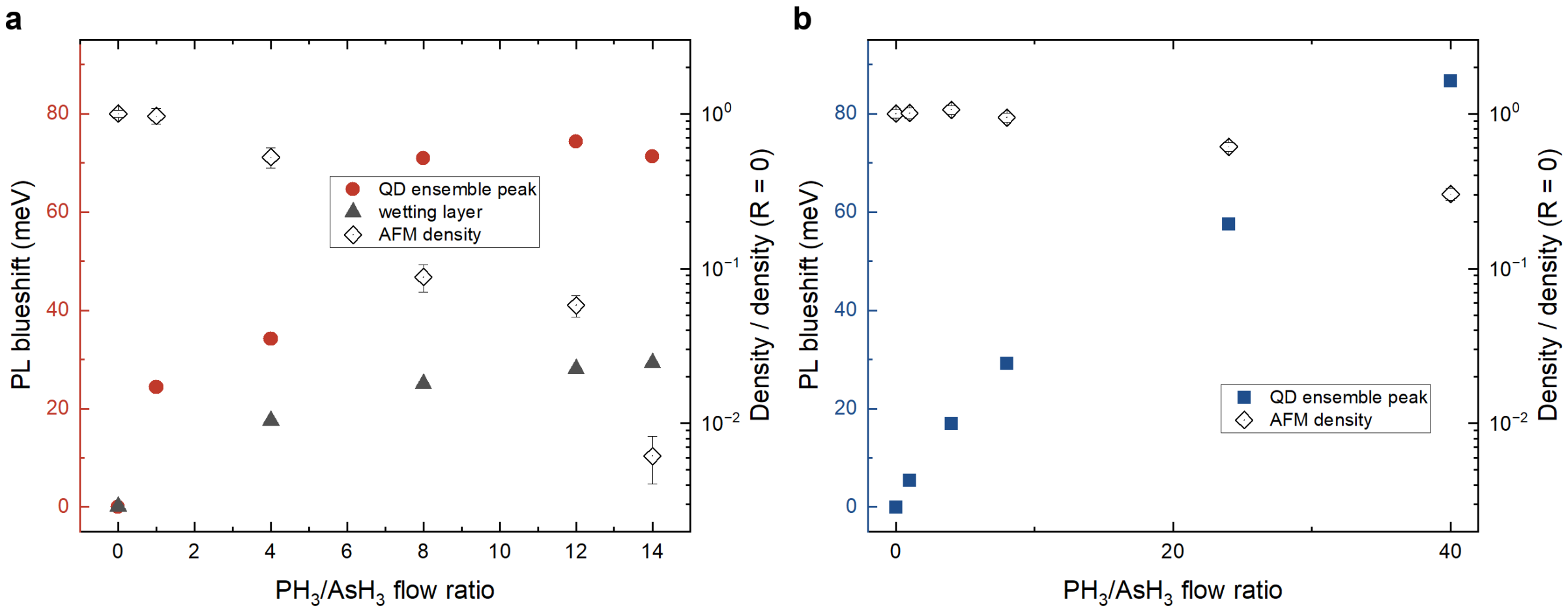

**Figure 4.** QD ensemble PL blueshift (left axis) and AFM-measured relative surface density (right axis) versus $PH_3/AsH_3$ flow ratio for a) series A and b) series B. Triangles in a) show the WL PL blueshift. Shifts and densities are relative to samples grown without $PH_3$ ($R = 0$). Absolute PL peak positions are in Table 1.

### *3.3. PL imaging and microPL across telecom C- and L-bands*

Figure 5 shows wide-field PL images of selected samples in the telecom spectral range. Using a 1550/40 nm band-pass filter, isolated bright emitters are resolved above the ensemble background. The active emitter density, as indicated by the PL signal, differs strongly between samples A4 and B4, amounting to $7.0×10^4$ $cm^{-2}$ and $2.5×10^6$ $cm^{-2}$, respectively. This ratio of about 36 is similar to the ratio of about 60 between their total QD densities measured by AFM. The lower densities obtained from PL imaging reflect the restricted spectral detection window.

In series A, the detected telecom-emitter density decreases from $4.7×10^5$ to $2.7×10^4$ $cm^{-2}$ from A2 to A6, while the corresponding fraction of the total QD population increases from approximately 0.1% to 1.1%. In series B, this fraction similarly increases from about 0.08% to 0.4%, despite reduced total QD density, indicating that C-band emitters originate from the high-energy tail of the ensemble distribution.

For sample A5, wide-field PL imaging with a long-pass spectral filter reveals several isolated bright spots. The total detected density is approximately $5.2×10^5$ $cm^{-2}$, of which $2.0×10^4$ $cm^{-2}$ correspond to strongly emitting centers within the 1500–1650 nm range. MicroPL spectra acquired from selected spots (i–iii) exhibit sharp emission lines in the telecom band, confirming the presence of spatially isolated QD emitters suitable for single-dot optical studies.

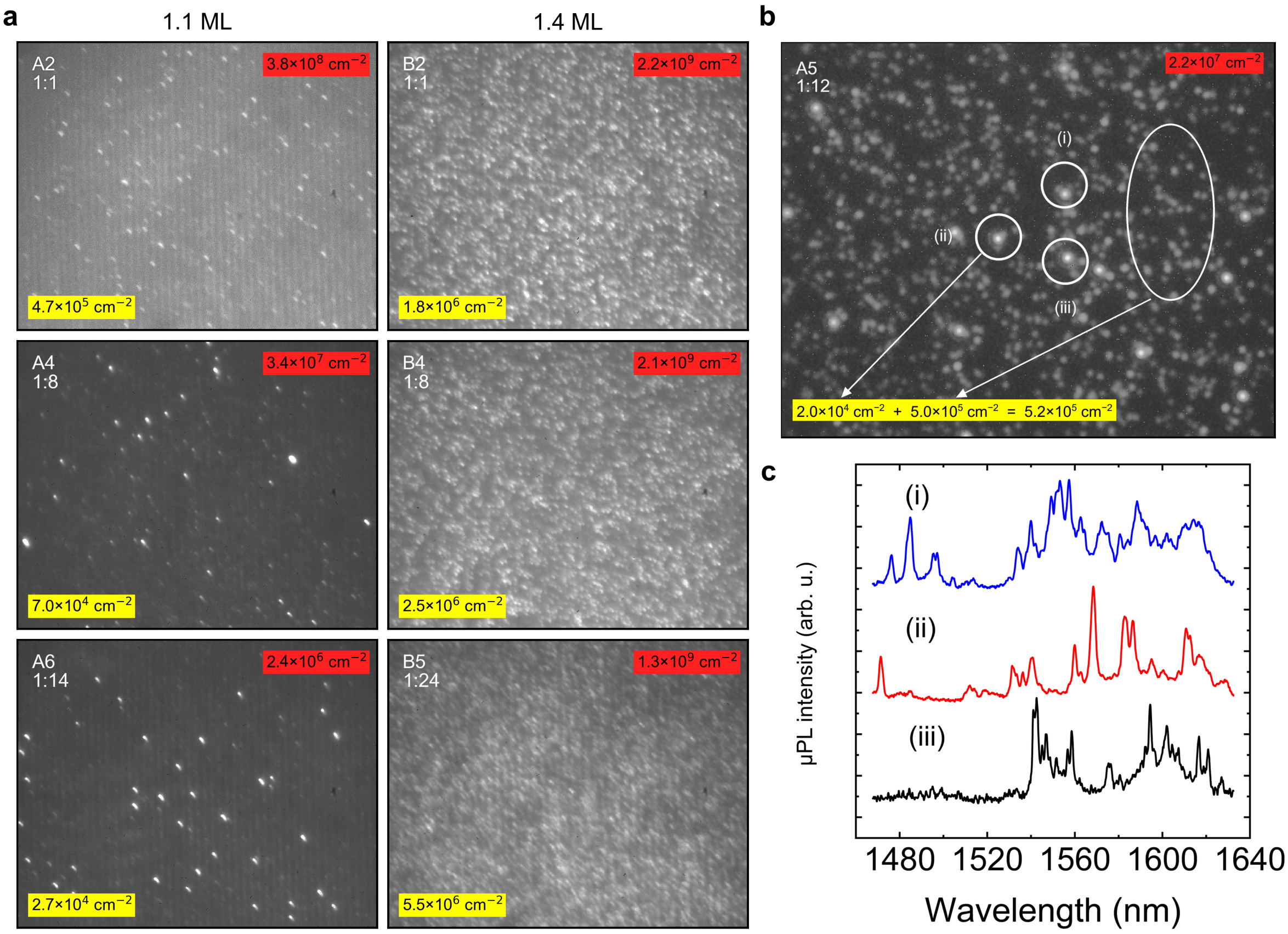

**Figure 5.** a) Wide-field PL images of selected samples from series A (1.1 ML) and B (1.4 ML), recorded through a 1550/40 nm band-pass filter. Red labels indicate QD densities obtained by AFM, while yellow labels denote the densities of optically active emitters within the detection band. b) Gamma-corrected PL image of sample A5 acquired using a 1500 nm long-pass filter. Circles mark the microPL measurement positions (i–iii); the yellow label indicates the estimated densities of bright and weaker-emitting centers. c) Corresponding microPL spectra recorded from spots (i–iii).

## 4. Discussion and conclusions

In the near-critical model of Berdnikov et al., the QD density follows $N = N_0\{1 - \exp[-\exp(\Gamma(h - h_c)/(h_c - h_{eq}))]\}$, saturating at $N_0$ well above the critical thickness $h_c$ and changing rapidly near the transition [29]. Phosphine co-flow may reduce $h - h_c$ through two mechanisms: phosphorus incorporation reduces lattice mismatch and increases $h_c$, while thickening of the wetting layer (from 2.7 to 5.0 ML, as reported by Michon et al.) leaves less material available for QD formation [28]. Consequently, series A, grown close to $h_c$, exhibits a rapid density reduction upon phosphine addition. In contrast, series B remains near the saturation regime, with its density decreasing only as $h - h_c$ approaches zero, while the composition-dependent emission energy shifts already at low phosphine co-flow. An increased V/III ratio can also reduce the density of sparse ensembles by enhancing In migration [29], and a similar contribution from $PH_3$ cannot be excluded.

The blueshift of the wetting layer emission in series A, despite the expected increase in its thickness [28], together with the nearly constant QD height in series B, suggests that phosphorus incorporation is the primary origin of the spectral shift. However, this interpretation remains indirect, as the QD composition was not measured. In series A, a height reduction of about 3 nm may additionally contribute to the blueshift. Moreover, AFM heights refer to uncapped QDs, whose morphology changes during capping [32], allowing comparisons between samples but not direct conversion into emission energies.

Figure 6 summarizes the relationship between QD density and emission wavelength. For deterministic fabrication, samples A4 and A6 provide spatially isolated C-band emitters with estimated mean nearest-neighbor distances of 19–30 µm, assuming a random spatial distribution. Their total QD densities do not exceed $3.4 \times 10^7$ $cm^{-2}$, corresponding to an average of 0.08 (A6) to 1.1 (A4) additional dots within a 2 µm-diameter device core. Within the ensemble PL FWHM, samples A5 and A6 reach the L-band, A4 and B5 the U-band, while only B6 extends into the C-band. Thus, the C-band emitters observed in A4–A6 originate from the short-wavelength tails of their ensemble distributions.

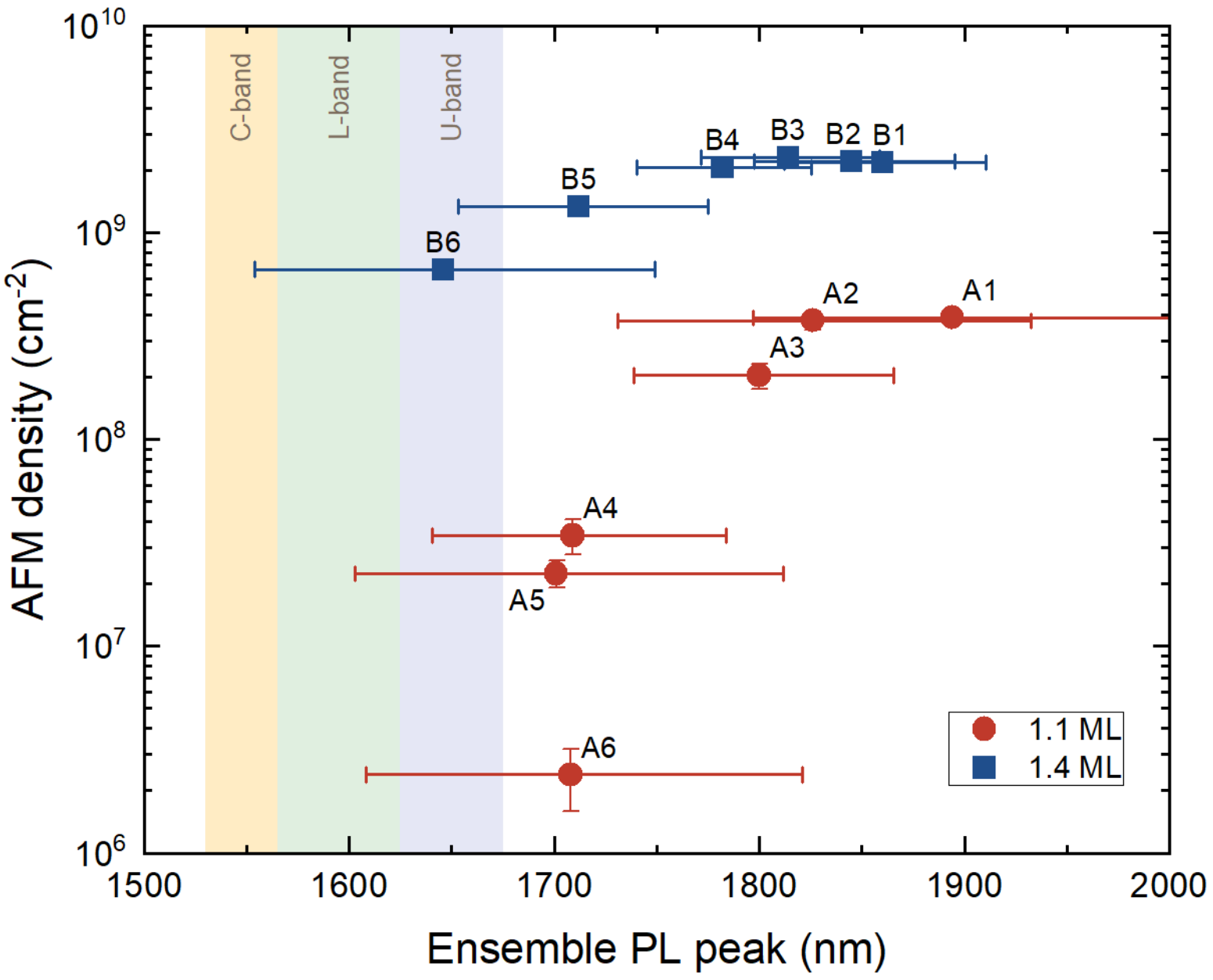

**Figure 6.** AFM density of the surface dots versus the ensemble PL peak of the buried dots for series A (1.1 ML, circles) and B (1.4 ML, squares); labels give the sample names (Table 1). Vertical bars show the uncertainty of the AFM density. Horizontal bars show the spectral width of the ensemble emission: the FWHM at 2 mW excitation from Table 1. Shaded areas mark the telecom C- (1530–1565 nm), L- (1565–1625 nm) and U-band (1625–1675 nm).

In summary, the $PH_3/AsH_3$ ratio required to reduce the density of MOVPE-grown InAs/InP QDs increases with InAs coverage. At 1.1 ML, the density can be tuned from $4\times10^8$ to $2\times10^6$ $cm^{-2}$, providing spatially isolated C-band emitters suitable for deterministic integration. At 1.4 ML, the emission can be blueshifted by approximately 29 meV while maintaining a nearly constant density of $2\times10^9$ $cm^{-2}$. The potential of this material platform for quantum photonics was further demonstrated in Ref. [33], using QDs grown under the A2 conditions (1.1 ML, $AsH_3$:$PH_3$ = 1:1) on a 20.5-pair InGaAsP/InP distributed Bragg reflector. Wide-field PL imaging enabled the localization of a single C-band emitter with a statistical precision of approximately 3 nm. Its charged exciton emission at 1549.5 nm exhibited a raw $g^{(2)}(0)$ of $0.059 \pm 0.002$ and a raw two-photon interference visibility of 51% within a 2 ns integration window (41% over the full wavepacket), achieved in an unprocessed planar structure without Purcell enhancement.

## Acknowledgements

We acknowledge financial support from the National Science Centre (Poland) within Projects No. 2023/50/E/ST7/00581 and 2025/57/B/ST7/04916 (TSUNAMI). P. H. was supported by the Polish National Agency for Academic Exchange under the Polish Returns program.

## Conflict of Interest

The authors have no conflicts to disclose.

## Data Availability Statement

The data that support the findings of this study are available from the corresponding author upon reasonable request.